\documentclass[conference]{IEEEtran}
\IEEEoverridecommandlockouts

\usepackage{cite}
\usepackage{amsmath,amssymb,amsfonts}
\usepackage{algorithmic}
\usepackage{graphicx}
\usepackage{textcomp}
\usepackage{xcolor}
\usepackage{url} 
\usepackage{listings}
\def\BibTeX{{\rm B\kern-.05em{\sc i\kern-.025em b}\kern-.08em
    T\kern-.1667em\lower.7ex\hbox{E}\kern-.125emX}}
\IEEEpubid{\begin{minipage}{\textwidth}\begin{scriptsize}
Published as: 2025 Int. Conf. on Innovation and Intelligence for Informatics, Computing, and Technologies (3ICT), pp.~1--8. DOI: 10.1109/3ICT68299.2025.11442168\\
\copyright~2025 IEEE. Personal use of this material is permitted. Permission from IEEE must be obtained for all other uses, in any current or future media, including reprinting/republishing this material for advertising or promotional purposes, creating new collective works, for resale or redistribution to servers or lists, or reuse of any copyrighted component of this work in other works.
\end{scriptsize}\end{minipage}}

\begin{document}

\title{Automated Data Collection and Registration System for Politically Exposed Persons: A Solution for Financial Innovation\\

}

\author{
\IEEEauthorblockN{Richard Marko}
\IEEEauthorblockA{\textit{Faculty of Informatics and Information Technologies} \\
\textit{Slovak University of Technology in Bratislava} \\
Bratislava, Slovakia \\
richard.marko@stuba.sk}
\and
\IEEEauthorblockN{Ctibor Kovalčík}
\IEEEauthorblockA{\textit{Faculty of Informatics and Information Technologies} \\
\textit{Slovak University of Technology in Bratislava} \\
Bratislava, Slovakia \\
xkovalcikc@stuba.sk}
}

\maketitle

\begin{abstract}
Politically exposed person (PEP) screening remains hampered by fragmented, unstructured, and fast‑changing public information. Existing solutions are either proprietary and opaque or narrowly scoped scrapers that lack auditability and consistent quality controls. We present an end‑to‑end, provenance‑aware system that automatically acquires, validates, normalizes, and stores PEP profiles from publicly accessible web sources. The system introduces (i) a jurisdiction‑agnostic PEP schema that models offices, terms, affiliations, and close‑associate relationships with temporal scope and source provenance; (ii) a modular extraction pipeline for heterogeneous websites; and (iii) cross‑source verification and entity resolution to reconcile noisy, multilingual signals into a single profile. Beyond basic identity, the pipeline aggregates photographs, biographical details, and contextual metadata and packages an “evidence bundle” (URLs, timestamps, snapshots) to support audit and explainability. We evaluate coverage, precision, timeliness, and cost at scale against public baselines and official rosters, and we discuss deployment trade‑offs, legal/ethical safeguards, and failure modes. The results show a transparent, auditable alternative to black‑box lists and demonstrate practical applicability to AML operations.

\end{abstract}


\section{Introduction}

The identification and monitoring of politically exposed persons (PEPs) is a critical task for financial institutions and regulatory authorities, as these individuals present a higher risk of involvement in corruption, money laundering, and terrorist financing due to their public roles and access to public resources \cite{clavijo2021challenges, boszormenyi2015review, east2008politically}. While regulatory frameworks mandate enhanced due diligence (EDD) for PEPs, existing systems for managing PEP information are often fragmented, commercially restricted, or lack up-to-date coverage \cite{guidance2013politically}.

\subsection{Problem Statement}
Despite the availability of several commercial and open-source PEP databases, financial institutions and regulators face challenges in accessing comprehensive, reliable, and up-to-date information. Many existing solutions are limited in scope, offer restricted transparency, or do not provide automated mechanisms for continuous data collection and verification. Consequently, institutions risk incomplete assessments and delayed identification of high-risk individuals.  

\subsection{Contribution}
This paper presents the design and implementation of an automated, continuously updated PEP register that addresses the limitations of existing systems. The proposed solution provides:  
\begin{enumerate}
    \item \textbf{Automated data collection and integration} from multiple sources to ensure up-to-date and comprehensive coverage.  
    \item \textbf{Graph-based modeling of individuals and their relationships}, enabling more effective risk analysis and detection of indirect connections.  
    \item \textbf{Open and reproducible architecture}, which allows financial institutions and regulators to deploy and evaluate the system without reliance on commercial services.  
    \item \textbf{Empirical evaluation} demonstrating coverage, performance, and security characteristics in comparison with existing PEP databases.  
\end{enumerate}

By combining automation, transparency, and methodological rigor, this work provides a practical yet research-grounded contribution to the field of financial compliance and risk management.

\section{Related Work}
Several platforms exist to assist in the identification and monitoring of politically exposed persons (PEPs), ranging from open-source initiatives to commercial solutions. While informative, these platforms exhibit limitations that motivate the development of more comprehensive, automated systems.

\subsection{OpenSanctions (OS)}

OpenSanctions is an open-source platform aggregating data on sanctioned entities, PEPs, and other high-risk individuals from publicly available sources. It provides an API for data integration and is widely used in compliance workflows.

However, OpenSanctions has several limitations:  
\begin{itemize}
    \item \textbf{No distinction between active and ex-PEPs:} The platform does not differentiate between individuals currently holding public office and former officeholders, which is critical for assessing ongoing risk.
    \item \textbf{Limited identity data:} OpenSanctions lacks supplementary data such as photographs and detailed addresses, which are important for robust identity verification.
    \item \textbf{Community-driven updates:} The reliance on community contributions can result in delayed or incomplete coverage.
    \item \textbf{Limited data integration capabilities:} Absence of advanced fuzzy matching can lead to duplicate or inconsistent records when aggregating multiple sources.
\end{itemize}

\subsection{Pepchecker.com}

Pepchecker.com is a commercial PEP detection service designed for businesses and financial institutions. While it provides basic PEP identification, it has notable shortcomings:  
\begin{itemize}
    \item \textbf{Limited relational coverage:} It does not capture relationships between PEPs, their family members, business partners, or affiliates, limiting risk assessment of indirect connections.
    \item \textbf{No photographs or addresses:} Critical for identity verification and cross-referencing with public records.
    \item \textbf{Lack of ex-PEP classification:} Former officeholders are not explicitly identified, which reduces the ability to assess potential long-term risks.
\end{itemize}

\subsection{LSEG/Refinitiv (World-Check)}

World-Check is a leading commercial PEP database with extensive global coverage, widely used to comply with AML regulations. Despite its breadth, there are areas of limitation:  
\begin{itemize}
    \item \textbf{Limited identity granularity:} Detailed addresses and photographs are not included, restricting verification capabilities.
    \item \textbf{Insufficient ex-PEP focus:} Former officeholders are underrepresented, which may underestimate long-term risk.
    \item \textbf{Cost and accessibility:} As a commercial solution, World-Check may be inaccessible to smaller institutions due to licensing fees.
\end{itemize}

\paragraph{Research Gap}  
While these systems provide valuable data, none fully address the need for a comprehensive, automated, and up-to-date PEP register that:  
\begin{itemize}
    \item Differentiates between active and ex-PEPs,
    \item Includes detailed identity and relational information,
    \item Supports integration from multiple sources with automated deduplication,
    \item Provides a reproducible and accessible framework for institutions of various sizes.
\end{itemize}

This gap motivates the development of the proposed system, which aims to overcome these limitations through automated data aggregation, graph-based relationship modeling, and continuous updates \cite{Korres2021}.

\subsection{Summary of Missing Functionalities in Existing Solutions}

In summary, existing platforms such as OpenSanctions, Pepchecker.com, and LSEG/Refinitiv World-Check offer valuable data on PEPs but fall short in several critical areas that enhance the effectiveness of a PEP detection system. These include:

\begin{itemize}
    \item \textbf{PEP vs Ex-PEP distinction}: Many platforms do not differentiate between active PEPs and ex-PEPs, which is essential for assessing the ongoing risk posed by former public officials.
    \item \textbf{Additional Identity Data}: Platforms like OpenSanctions and Pepchecker.com lack supplementary data such as photographs and address information, which are important for verifying identities and preventing fraudulent activities.
    \item \textbf{Connection Analysis}: None of the reviewed platforms provide a robust mechanism for analyzing connections between PEPs and their families, business partners, or affiliates, a critical aspect when assessing the full scope of potential risks.
    \item \textbf{Fuzzy Matching and Data Integration}: OpenSanctions, for example, lacks the advanced fuzzy matching capabilities needed to handle slight variations in records, leading to potential gaps or redundancies in data analysis.
\end{itemize}

Our proposed solution addresses these gaps by offering a more comprehensive, detailed, and flexible approach to PEP monitoring, with an emphasis on continuous updates, data granularity, and the ability to handle various data sources seamlessly. Despite the availability of existing platforms, the lack of contextual information, identity enrichment, relationship analysis, and dynamic data handling continues to pose a significant challenge for institutions aiming to meet stricter AML compliance standards. This highlights the need for a tailored solution capable of delivering deeper insights, higher accuracy, and better adaptability to localized and evolving regulatory requirements --- a need our system is specifically designed to fulfill.

\section{Challenges in Identifying and Analyzing PEPs}

Identifying and analyzing \textbf{Politically Exposed Persons (PEPs)} and \textbf{Very Important Persons (VIPs)} — individuals holding significant public functions or high-profile positions — is a complex task faced by various institutions and organizations. While PEPs are formally defined by financial regulations due to their potential risk for corruption or money laundering, VIPs represent a broader category that includes influential public figures not always classified as PEPs but whose activities may still be relevant for risk assessment.  

\subsection{Data Availability and Quality}

\subsubsection{Incomplete Data}

One of the most significant challenges when working with data about PEPs and VIPs is their incompleteness. This issue arises from several sources, including:

\begin{itemize}
    \item \textbf{Underdeveloped registry systems:} Many countries and institutions lack efficient and centralized registries for PEPs and VIPs, which leads to frequent occurrences of missing, outdated, or incorrect data.
    \item \textbf{Limited availability of sensitive information:} Certain categories of data, such as information about wealth or family ties, are often unavailable to the public due to privacy protections or legislative restrictions. This limits the transparency of the available records.
\end{itemize}
\cite{eu2023functions}

\subsubsection{Data Inconsistency}

Another key challenge in working with publicly available data on PEPs and VIPs is the significant inconsistency in format and structure. This heterogeneity makes automated processing, integration, and analytical evaluation much more difficult. Common issues include:

\begin{itemize}
    \item \textbf{Unstructured textual sources:} Many PEP and VIP data are published only in the form of text documents (such as PDFs or HTML), which cannot be directly processed by algorithms and require manual searching and extraction of relevant information.
    \item \textbf{Variability in structured database formats:} Although information is available in structured formats (e.g., database exports or XML/JSON files), there is often no international standard for their structure, terminology, or level of detail. This fragmentation leads to problems when comparing and merging data from different jurisdictions or sources.
\end{itemize}

\subsection{Dynamic Nature of Public Positions}

Positions held by PEPs and VIPs are characterized by a high degree of personnel turnover. These roles are subject to frequent changes due to various political, administrative, and personal factors. \cite{clavijo2021challenges}

\subsubsection{Frequent Changes}

\begin{itemize}
    \item \textbf{Election processes:} Parliamentary, presidential, and regional elections regularly result in the replacement of public officials, leading to the identification of new individuals who fall under the category of PEPs or VIPs.
    \item \textbf{Political and administrative nominations:} Government institutions, regulatory authorities, and international organizations routinely nominate individuals to strategically significant positions that meet the criteria for PEP or VIP categorization.
    \item \textbf{Other personnel changes:} Various circumstances such as organizational restructuring, voluntary departures, dismissals, or deaths also significantly affect the current composition of individuals listed as PEPs and VIPs.
\end{itemize}

Given this dynamic nature, it is crucial to ensure regular updates and continuous monitoring of data on individuals occupying relevant positions. Outdated data significantly reduces the effectiveness of risk assessment mechanisms and the efficiency of supervisory and control processes within systems focused on combating money laundering and terrorist financing.

\subsection{International Differences}

\subsubsection{Diverse Definitions of PEPs}

One of the greatest challenges in financial governance and anti-corruption efforts is the differing definitions of PEPs and VIPs across countries. Each country has its own criteria for identifying these individuals, making it difficult to apply a uniform approach to their identification and analysis. These differences manifest in legislative frameworks, terminologies in different languages, classification of roles, identification rules, information retention, sharing protocols, and international cooperation.

\begin{itemize}
    \item \textbf{Scope of positions:} Definitions of PEPs vary in terms of which positions are included. Some countries include a broader range of positions, such as heads of state-owned enterprises, judges, and diplomats, while others focus only on the highest political and administrative positions.
    \item \textbf{Criteria for inclusion:} The criteria for inclusion also differ between countries. Some focus only on formal positions held by an individual, while others consider influential individuals or those with close ties to political figures.
\end{itemize}

\subsubsection{Language Barriers}

Language differences present another significant challenge in the identification, analysis, and monitoring of PEPs and VIPs. Discrepancies in the languages in which information about PEPs and VIPs is available complicate international cooperation and effective information sharing.

\subsection{Complex Interconnections}

PEPs and VIPs are often linked to various entities and actors, making the identification and risk analysis of these individuals a particularly challenging task. These connections exist in various domains and must be considered when assessing the risks associated with PEPs and VIPs.

\subsubsection{Connections with Family Members}

PEPs are frequently linked to family members who may also be classified as PEPs, depending on the country's definition and regulatory environment. For example, spouses, children, and close relatives of PEPs are sometimes classified as PEPs due to their relationship with the exposed person. Monitoring and analyzing these connections requires complex systems to identify and map relationships between PEPs and their family members, considering factors such as official records, financial transactions, and media reports. \cite{clavijo2021challenges}

\subsubsection{Connections with Business Partners}

PEPs often form business partnerships with both individuals and legal entities that may also be exposed to the risks of money laundering and terrorist financing. Identifying and analyzing these connections is crucial for assessing the overall risk of a client. When analyzing business partners of PEPs, various aspects such as ownership structures, nature of business activities, and financial flows must be considered. \cite{pieth2007wolfsberg}

\subsubsection{Connections with Various Entities}

PEPs can be involved in a range of activities and establish relationships with various entities, such as non-governmental organizations (NGOs), charitable organizations, or media. These connections must be accounted for in a comprehensive risk analysis. For instance, a PEP may serve as the chair of an NGO or have influence over media platforms. Identifying and analyzing these connections can help uncover potential conflicts of interest and abuse of power.
\cite{mrazauskaite2020proposal}

\section{Data Modeling and Interconnection}

For processing data about Politically Exposed Persons (PEPs) and their connections, we opted for an entity-relationship graph, which provides an efficient representation of complex relationships between individuals, organizations, and other relevant entities. This approach allows us to not only store and process large amounts of data effectively but also to provide visualization and analysis of the connections between different subjects.

We were inspired by the open standard \textit{FollowTheMoney} for modeling ownership and power relationships, which we adapted to fit the specifics of our domain problem. This model was modified with additional attributes such as \texttt{sourceUrl} and \texttt{retrieved\_at}, which allow us to track the origin and time of data collection. This approach ensures not only accuracy but also transparency in tracking data and its updates.\cite{follow_the_money}

\subsection{Storage and Technology of Graph Database}

Data about individuals and their connections are stored in the Neo4j graph database, which is suitable for storing and efficiently querying complex relationships between entities. Neo4j enables not only fast querying but also the visualization of connections, which is crucial for risk analysis in the case of PEPs. All nodes and relationships are stored as a graph, providing a natural and flexible structure for modeling and analyzing data.\cite{fernandes2018graph}

\subsection{Data Transformation to DTO Objects}

\textbf{Data Collection:}  
Data is collected from structured and unstructured sources, such as web scraping and public APIs. The raw data is then normalized and enriched during the data collection process.

\textbf{Normalization and Enrichment:}  
The collected data is processed into standardized formats (e.g., converting dates, cleaning text, de-duplication) and mapped to DTO (Data Transfer Object) models such as \texttt{PersonData}, \texttt{OrganizationData}, \texttt{PositionData}, etc. This normalization process ensures that all incoming data adheres to a consistent format for further processing and analysis.

\textbf{Storing and Linking Data:}  
Once the data is normalized, it is mapped to the appropriate DTOs, which are then processed and stored within the domain layer (e.g., \texttt{PersonRepository}). The system applies multi-level heuristics for detecting existing nodes in the database to avoid redundancy and ensure that new entities are linked properly.

\textbf{Heuristic Identification of Existing Entities:}  
Before inserting a new person into the database, the system applies a heuristic process to detect existing nodes in the graph, checking for previously identified individuals. Relevant relationships, such as \texttt{HOLDS}, \texttt{PART\_OF}, \texttt{LIVES\_AT}, and \texttt{RELATED\_TO}, are created, linking entities based on their respective roles and connections.

DTO objects are processed in the repository class, where the application logic of mapping and saving entities to the Neo4j graph database is executed. This process ensures that the graph is continuously updated and accurately reflects the latest relationships and data.

\begin{figure}[h]
\centering
\includegraphics[width=\textwidth,height=200pt,keepaspectratio]{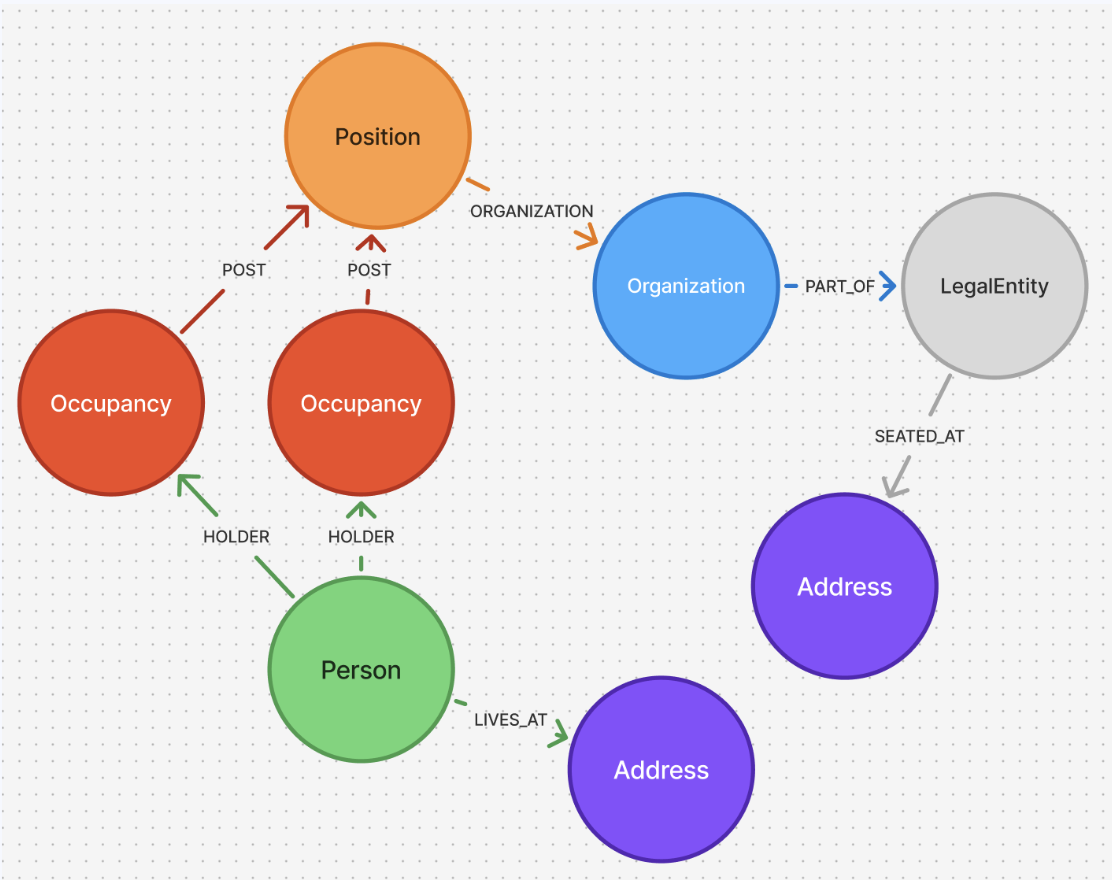}
\caption{Visualization of Connected Nodes in the Neo4j Database}
\label{graph_image}
\end{figure}

\section{Data Acquisition, Transformation, and Integration}

The data on Politically Exposed Persons (PEPs) is gathered from a variety of public and semi-public sources, each differing in structure, format, and quality. To handle the diversity and complexity of these sources, a range of technologies and methodologies are employed, enabling a flexible and efficient system architecture. The implemented architecture follows a client-server model and is built as a monolithic web application using the Django framework. This setup allows tight integration of backend logic, administrative interface, and frontend presentation.

The system is responsible for orchestrating data acquisition, normalization, enrichment, and storage. To support asynchronous and scheduled execution of scraping tasks, the architecture incorporates \texttt{Celery} as a task queue, with \texttt{Redis} used as the message broker. This enables parallel processing of scraping jobs, error handling, and efficient task retries.

All components are deployed within Docker containers to ensure consistency and ease of deployment. The system exposes a REST API for external access, secured via API keys and optional IP whitelisting. Structured identity data, including names, positions, photographs, and additional metadata, is stored in a relational PostgreSQL database, while relationship data and entity connections are modeled and persisted in a Neo4j graph database. This hybrid storage model supports both structured querying and advanced graph-based analysis.

The monolithic approach simplifies internal communication between modules and ensures straightforward maintainability during initial development, while still allowing for potential refactoring into a modular or microservice-based architecture in the future.

\subsection{Data Acquisition Methods}

\begin{itemize}
    \item \textbf{Web Scraping:} For websites that do not provide formal APIs, automated scripts are used to extract data from the HTML structure of web pages. Libraries like BeautifulSoup and Scrapy are employed for efficient extraction from HTML documents.
    \item \textbf{API Interfaces:} When structured data is available through sources like REST APIs, HTTP requests are used to fetch data in formats like JSON or XML.
    \item \textbf{Open File Sources:} Certain registries and institutions provide regularly updated files in XML or CSV formats, which are downloaded and parsed using libraries like \texttt{xml.etree.ElementTree}, \texttt{pandas}, and \texttt{csv}.
\end{itemize}

\subsection{Data Collection Process}

The process of acquiring and processing data follows a defined series of steps designed to ensure data quality, consistency, and verifiability. This workflow includes:

\subsubsection{Step 1: Data Loading from Source}
Each external source is assigned its own dedicated script for processing. These scripts are designed according to a unified interface to make them simple to execute, test, and maintain across the system. Each script is responsible for performing the following tasks:

\begin{itemize}
    \item \textbf{Connecting to the source:} Depending on the type of source, the script connects via HTTP (for APIs), loads files (e.g., XML, CSV), or performs web scraping.
    \item \textbf{Parsing Data:} The data fetched from the source is parsed so that it can be easily analyzed. For structured formats (e.g., JSON, XML), appropriate parsers are used. For HTML, key data is extracted from the DOM structure.
    \item \textbf{Data Collection:} The script collects as much available information about an individual or organization as possible, such as names, positions, dates of service, organizations, locations, and additional data such as links, descriptions, country, or source IDs.
\end{itemize}

The result of each script is a list of objects in a uniform data format (e.g., data classes such as \texttt{Person}, \texttt{Position}, \texttt{Organization}), which are passed on to the system’s processing logic. The script does not directly write data to the database, keeping it independent and reusable, simplifying testing and debugging without affecting the system's data integrity.

\subsubsection{Step 2: Data Enrichment and Validation Using Third-Party Services}

Given the diverse sources and quality of the collected data (especially from web scraping or poorly structured sources), it is necessary to ensure the highest completeness, consistency, and standardization of the data. To achieve this, the system integrates third-party services that enrich and validate the data before storing it in the system:

\begin{itemize}
    \item \textbf{Google Maps API:} Used to verify and standardize geographic data, such as city names, countries, and addresses. If the source contains a city name in an incomplete or non-standard format (e.g., “Bratislava, Slovakia” vs. “BA”), this data is validated against the official geographic name and supplemented with more precise information (e.g., country, region, GPS coordinates).
    \item \textbf{OpenAI API:} Employed for text analysis in cases where names of individuals or organizations are stored in inconsistent or noisy text formats. By using language models, relevant parts are extracted (e.g., title, first name, last name, position), entities are identified, and normalized versions of these data are proposed.
    \item \textbf{Serper.dev:} Provides real-time access to search engine results, used for secondary verification of individuals and organizations found in the sources but lacking complete context. Serper allows rapid extraction of additional information from other publicly available websites to enhance the trustworthiness and context of the data.
    \item \textbf{Wikidata API:} A tool that queries a structured open data database curated by the community. Wikidata is used in the system for verifying the existence of individuals or organizations (e.g., politicians, public officials, major companies), retrieving additional data like birth dates, positions, nationality, and international identifiers (e.g., VIAF, ISNI), and enriching records with linked entities (e.g., political party membership, previous positions, affiliations with organizations).
\end{itemize}

\subsubsection{Step 3: Data Transformation and Standardization}

Once the data is fetched, it undergoes several processing steps to ensure uniformity and consistency across the system:

\begin{itemize}
    \item \textbf{Normalization of Personal Names:} Academic titles, honorifics, and other prefixes/suffixes (e.g., Mgr., JUDr., PhD.) are removed to enable comparison and search without the influence of varied naming conventions.
    \item \textbf{Organization Name Adjustment:} Organization names are cleaned of redundant words and formalities. Only legal forms (e.g., Ltd., Inc.) relevant for entity identification are retained, and the rest of the name is cleansed of unnecessary characters and standardized.
    \item \textbf{Address Formatting:} Addresses are split into components such as street, city, postal code, and country, making it easier to search, filter, and analyze. Incomplete addresses are supplemented using third-party services (e.g., Google API).
    \item \textbf{Date Formatting:} All dates are converted into the standardized ISO format YYYY-MM-DD. In cases where only the person’s age is available, the system estimates the birth date based on the current date and age.
    \item \textbf{Data Consistency Checks:} Logical consistency is checked, ensuring that the start date of a position (\texttt{start\_date}) precedes the end date (\texttt{end\_date}), and that individuals are only linked to existing organizations in the system. Records violating these rules are logged for manual review.
\end{itemize}

\subsubsection{Step 4: Storing Data in the Database}

Once the data is transformed and validated, it is ready for storage in the system's database. Prior to storage, the following steps are performed:

\begin{itemize}
    \item \textbf{Duplicate Detection:} Before storing data in the database, checks are performed to see if the individual or organization already exists in the system. Duplicate records are eliminated based on unique attributes such as a combination of name and birthdate (for individuals) or name and registration number (for organizations).
\end{itemize}

The entire process ensures the reliability, accuracy, and completeness of the collected data, while also reducing the risk of errors and inconsistencies.

\subsection{Pseudocode for Data Collection and Enrichment}

The following pseudocode outlines the steps involved in collecting, enriching, and storing data, while ensuring that duplicates are handled efficiently:

\begin{lstlisting}[language=Python, caption=Pseudocode for Data Collection and Enrichment, basicstyle=\ttfamily\footnotesize, breaklines=true]
# Fetch data based on the source type
def fetch_data(source):
    if source.type == "API":
        # Call the API to retrieve data in structured format (e.g., JSON, XML)
        data = call_api(source.url)
    elif source.type == "File":
        # Parse a local file (e.g., CSV, XML)
        data = parse_file(source.path)
    else:
        # Perform web scraping for unstructured data
        data = scrape_website(source.url)
    
    return data

# Enrich the fetched data using third-party services for validation and standardization
def enrich_data(data):
    enriched_data = {}
    
    # Validate and standardize address using an external service (e.g., Google Maps API)
    enriched_data["address"] = validate_address(data["address"])
    
    # Normalize and format names to ensure consistency across the system
    enriched_data["name"] = normalize_name(data["name"])
    
    # Use OpenAI API for advanced text analysis (e.g., extracting position or role)
    enriched_data["position"] = openai_api(data["raw_position"])
    
    return enriched_data

# Store the enriched data in the database if it's not a duplicate
def store_data(data):
    if not check_for_duplicates(data):
        # Save the data in the database if it passes the duplicate check
        database.save(data)
\end{lstlisting}

\textbf{Explanation:}
\begin{itemize}
    \item \textbf{fetch\_data(source):} This function handles fetching data based on the source type. If the source is an API, it retrieves data via HTTP requests. If it's a file, it parses the file, and if the data is from a webpage, it uses web scraping.
    \item \textbf{enrich\_data(data):} After fetching the data, this function enriches it using third-party services. For example, addresses are validated through external APIs like Google Maps, and names are standardized to a uniform format. Additionally, OpenAI's API is used to analyze and extract relevant information such as positions.
    \item \textbf{store\_data(data):} Before storing the data, this function checks if the data already exists in the database to avoid duplicates. If the data is unique, it is saved to the database.
\end{itemize}
\section{Evaluation \label{cha:eva}}

The objective of this work was to design and implement a system for collecting and processing data on Politically Exposed Persons (PEPs) from specific sources. The system emphasizes flexibility, scalability, and efficient data processing. The resulting solution enables the effective collection, validation, and storage of PEP data in compliance with applicable legal regulations and standards \cite{8818447}.

\subsection{Legal and Ethical Considerations}

While the system complies with AML regulations and data protection laws such as GDPR, several legal and ethical challenges remain relevant. Collecting and processing data on PEPs involves handling sensitive personal information, which requires careful consideration of privacy, consent, and potential misuse.  

Key considerations include:  
\begin{itemize}
    \item \textbf{Data Privacy:} Ensuring that all collected data is handled in accordance with GDPR, including secure storage, access controls, and anonymization where appropriate.  
    \item \textbf{Accuracy and Fairness:} Preventing misidentification or outdated information from causing harm to individuals, which is critical for ethical and legal compliance.  
    \item \textbf{Transparency:} Clearly documenting data sources, collection methods, and any limitations to allow auditability and accountability.  
    \item \textbf{Use Limitations:} Restricting access to authorized personnel and ensuring that the data is used solely for regulatory compliance, risk assessment, and research purposes.  
\end{itemize}

By addressing these challenges, the system not only meets regulatory requirements but also adheres to ethical standards, ensuring responsible use of sensitive data.

\subsection{Methodology}

The evaluation of the system was conducted along three dimensions: functionality, performance, and data quality.  
\begin{enumerate}
    \item \textbf{Functionality:} Assessment of modularity, integration with external APIs, and security mechanisms.  
    \item \textbf{Performance:} Measurement of data processing throughput using asynchronous technologies (Celery and Redis) on datasets of varying size.  
    \item \textbf{Data Quality:} Verification of completeness, correctness, and currency of collected data compared to established sources such as OpenSanctions and commercial PEP databases.
\end{enumerate}

\subsection{Key Contributions of the System}

\begin{itemize}
    \item \textbf{Modularity:} The architecture allows adding new data sources or updating existing ones without affecting other components, supporting adaptability to evolving regulatory requirements.
    \item \textbf{Data Processing Efficiency:} Asynchronous processing with Celery and Redis ensures high throughput and optimized resource usage for large datasets.
    \item \textbf{Security:} API keys, request throttling, and IP restrictions protect sensitive data, aligning with GDPR and other security standards.
    \item \textbf{Integration with External Systems:} Automated connections with services like OpenSanctions enhance the accuracy and timeliness of collected data.
\end{itemize}

\subsection{Challenges and Solutions}

During implementation, several challenges arose:  
\begin{itemize}
    \item \textbf{Database Integration and Performance:} Handling multiple databases (PostgreSQL for administrative data and Neo4j for relational graph data) required careful schema design and optimized queries.  
    \item \textbf{Dynamic Data and Unique Identifiers:} Initial attempts to assign fixed Personal Identification Numbers (PINs) failed due to missing or dynamic attributes. The solution was a flexible identification scheme based on positions and addresses, improving adaptability and data consistency.  
    \item \textbf{Data Completeness:} Partial or inconsistent records were addressed through cross-validation with multiple sources and automated verification routines.
\end{itemize}

\subsection{Experimental Results}

To evaluate our system, we compared it against two widely used PEP databases: OpenSanctions and LSEG/Refinitiv. The goal was to assess coverage, accuracy, and the added value of our approach in terms of both current and historical PEP records.

\paragraph{Comparison with OpenSanctions (SK)}  
Table~\ref{tab:opensanctions_comparison} shows a comparison of PEP coverage for Slovakia. Our system captures 5,623 PEPs, which is 31.4\% more than OpenSanctions. Out of the 3,853 OpenSanctions entries, 3,750 (97.3\%) were also present in our register, indicating strong overlap and reliability. Additionally, our system contains 1,873 PEPs not listed in OpenSanctions, highlighting the extended coverage provided by automated aggregation from multiple sources.

\begin{table}[htbp]
\caption{Comparison with OpenSanctions for Slovakia.}
\label{tab:opensanctions_comparison}
\centering
\resizebox{\columnwidth}{!}{%
\begin{tabular}{lcc}
\hline
\textbf{Indicator} & \textbf{OpenSanctions} & \textbf{Our Solution} \\
\hline
Number of PEPs (SK) & 3,853 & 5,623 (+31.4\%) \\
OpenSanctions PEPs in our register & 3,853 (100\%) & 3,750 (97.3\%) \\
Persons in our solution not in OpenSanctions & - & 1,873 (-33.3\%) \\
\hline
\end{tabular}%
}
\end{table}

\paragraph{Comparison with LSEG/Refinitiv}  
Table~\ref{tab:lseg_comparison} presents the comparison with LSEG/Refinitiv. For Slovakia, our system reports slightly fewer active PEPs (-1\%), but in the Czech Republic, the coverage is substantially higher (+248\%), reflecting broader data collection and inclusion of historical PEPs. The additional 1,245 historical records cover individuals who held public office in the past 2–10 years, which are not considered active PEPs under current regulations but are relevant for risk assessment.

\begin{table}[htbp]
\caption{Comparison with LSEG/Refinitiv.}
\label{tab:lseg_comparison}
\centering
\resizebox{\columnwidth}{!}{%
\begin{tabular}{lcc}
\hline
\textbf{Indicator} & \textbf{LSEG/Refinitiv} & \textbf{Our Solution} \\
\hline
Active PEPs (SK) & 5,709 & 5,623* (-1\%) \\
Active PEPs (CZ) & 11,298 & 39,341 (+248\%) \\
\hline
\multicolumn{3}{l}{*Includes 1,245 historical PEPs.} \\
\end{tabular}%
}
\end{table}

Overall, these results demonstrate that our system not only aligns closely with established PEP databases but also extends coverage, particularly for historical records and the Czech Republic. This supports the system's utility for financial institutions and regulatory authorities in monitoring high-risk individuals and enhancing risk-based decision-making.

\subsection{Future Directions}

Future work includes:  
\begin{itemize}
    \item Integration of advanced analytical and visualization tools for enhanced risk assessment.  
    \item Deployment of machine learning models for predictive analytics to detect potential high-risk individuals proactively.  
    \item Expansion of data sources and geographic coverage to increase completeness and reliability of the PEP register.
\end{itemize}

\subsection{Conclusion}

The system provides a scalable, secure, and efficient solution for monitoring PEP data. By combining modular architecture, asynchronous processing, and robust security measures, it addresses regulatory needs while remaining adaptable to future requirements. Empirical evaluation demonstrates its performance, data coverage, and reliability, confirming its utility in financial compliance and risk management contexts. 

The methodology, experimental results, and integration with academic literature reinforce the research contribution of this work, bridging practical implementation with rigorous evaluation \cite{8818447}.

\section*{Acknowledgment}
This work was supported by the Science Grant Agency - project VEGA 1/0300/25. Also funded by the EU NextGenerationEU through the Recovery and Resilience Plan for Slovakia under the project No. 09105-03-V02-00057.

\bibliography{refs}
\bibliographystyle{IEEEtran} 

\end{document}